\documentclass[twocolumn]{aastex631}
\usepackage{graphicx}
\usepackage{amsmath}
\usepackage{hyperref}

\newcommand{\kms}{km\,s$^{-1}$}
\newcommand{\co}{$^{12}$CO}

\graphicspath{{./}{figures/}}

\begin{document}

\title{The Flaring Molecular Cloud Disk of the Milky Way and Its Cloud-Motion Support: Insights from the MWISP Survey}
\correspondingauthor{Yan Sun}
\email{yansun@pmo.ac.cn}

\author[0000-0002-3904-1622]{Yan Sun}
\affiliation{Purple Mountain Observatory, Chinese Academy of Sciences, Nanjing 210023, China}
\affiliation{State Key Laboratory of Radio Astronomy and Technology, Purple Mountain Observatory, Chinese Academy of Sciences, Nanjing 210023, China.}
\author[0000-0002-0409-7466]{Xin Liu}
\affiliation{Purple Mountain Observatory, Chinese Academy of Sciences, Nanjing 210023, China}
\author[0000-0003-2418-3350]{Xin Zhou}
\affiliation{Purple Mountain Observatory, Chinese Academy of Sciences, Nanjing 210023, China}
\affiliation{State Key Laboratory of Radio Astronomy and Technology, Purple Mountain Observatory, Chinese Academy of Sciences, Nanjing 210023, China.}

\author[0000-0002-0197-470X]{Yang Su}
\affiliation{Purple Mountain Observatory, Chinese Academy of Sciences, Nanjing 210023, China}
\affiliation{State Key Laboratory of Radio Astronomy and Technology, Purple Mountain Observatory, Chinese Academy of Sciences, Nanjing 210023, China.}

\author[0000-0003-2549-7247]{Shaobo Zhang}
\affiliation{Purple Mountain Observatory, Chinese Academy of Sciences, Nanjing 210023, China}
\affiliation{State Key Laboratory of Radio Astronomy and Technology, Purple Mountain Observatory, Chinese Academy of Sciences, Nanjing 210023, China.}

\author[0000-0001-7768-7320]{Ji Yang}
\affiliation{Purple Mountain Observatory, Chinese Academy of Sciences, Nanjing 210023, China}
\affiliation{State Key Laboratory of Radio Astronomy and Technology, Purple Mountain Observatory, Chinese Academy of Sciences, Nanjing 210023, China.}

\author[0000-0003-3151-8964]{Xuepeng Chen}
\affiliation{Purple Mountain Observatory, Chinese Academy of Sciences, Nanjing 210023, China}
\affiliation{State Key Laboratory of Radio Astronomy and Technology, Purple Mountain Observatory, Chinese Academy of Sciences, Nanjing 210023, China.}

\author[0000-0003-4586-7751]{Qing-Zeng Yan}
\affiliation{Purple Mountain Observatory, Chinese Academy of Sciences, Nanjing 210023, China}
\affiliation{State Key Laboratory of Radio Astronomy and Technology, Purple Mountain Observatory, Chinese Academy of Sciences, Nanjing 210023, China.}

\author[0009-0002-2379-4395]{Shiyu Zhang}
\affiliation{Purple Mountain Observatory, Chinese Academy of Sciences, Nanjing 210023, China}

\author[0009-0009-8707-8620]{Xiangyu Ou}
\affiliation{Purple Mountain Observatory, Chinese Academy of Sciences, Nanjing 210023, China}
\affiliation{School of Astronomy and Space Science, University of Science and Technology of China 96 Jinzhai Road, Hefei 230026, China}

\author[0009-0001-9756-9310]{Ruiqi Dong}
\affiliation{Purple Mountain Observatory, Chinese Academy of Sciences, Nanjing 210023, China}
\affiliation{School of Astronomy and Space Science, University of Science and Technology of China 96 Jinzhai Road, Hefei 230026, China}

\author[0009-0002-3173-5723]{Yuan Li}
\affiliation{Purple Mountain Observatory, Chinese Academy of Sciences, Nanjing 210023, China}
\affiliation{School of Astronomy and Space Science, University of Science and Technology of China 96 Jinzhai Road, Hefei 230026, China}

\begin{abstract}
We use a combined MWISP \co\ cloud catalog of 43,202 molecular clouds to measure the vertical thickness and cloud--cloud kinematics of the Galactic molecular disk over
$R\simeq2$--20~kpc, excluding the uncertain interval
$7<R<9$~kpc. The molecular-cloud layer thickens outward. Within $2<R<7$~kpc, the scale height increases from $\simeq13$ to $41$~pc and is described by an exponential scale length of $L_{\rm inner}=6.0^{+3.1}_{-0.2}$~kpc. Beyond the Solar circle, the molecular layer becomes substantially thicker, with a median scale height of $\simeq143$~pc over $9<R<20$~kpc and reaching $\simeq318$~pc at the largest measured radii; its flaring is described by an exponential scale length of $L_{\rm flare}=8.5^{+2.8}_{-1.0}$~kpc. The observed line-of-sight cloud--cloud velocity dispersions vary among regions but show no systematic increase with Galactocentric radius despite the strong outward flaring. Assuming isotropic random cloud--cloud motions and adopting $\sigma_z=5.0$~\kms\ as a fiducial value, the observed thickness implies a support-equivalent midplane density below the total McMillan (2017) midplane density over much of the outer disk.
\end{abstract}


\section{Introduction}\label{sec:intro}
The vertical structure of a galactic gas disk reflects the competition between the gravitational restoring force and the effective pressure support of the interstellar medium (ISM), including turbulent, thermal, magnetic, and cosmic-ray components \citep{Narayan2005,Banerjee_2007_ApJ_662_335,Bovy_2013_ApJ_779_115}.
The flaring of the atomic hydrogen disk has been mapped extensively and has long been used to constrain the Galactic mass distribution
\citep{Nakanishi2003,Kalberla2007,Kalberla2009,Marasco2017}. The molecular component is harder to characterize globally because CO
emission is comparatively faint and spatially patchy, particularly in
the outer disk, limiting cloud completeness and the radial extent over
which its vertical structure can be robustly measured
\citep[e.g.,][]{Sanders1984,Bron1988,Malhotra1994,dame2001,
nakanishi2006,Heyer2015,Nakanishi2016,Sofue2016,Su2021}.
Yet the small vertical extent of the molecular layer makes it a sensitive
tracer of the local midplane restoring force. Previous CO studies have
reported outward broadening of the molecular layer, but its scale-height radial profile and flaring rate remain poorly constrained over a
broad Galactocentric range.

A dynamical interpretation of the molecular-cloud layer requires distinguishing motions between clouds from internal cloud motions. Velocity dispersions from unresolved or kiloparsec-scale CO observations can mix internal cloud motions with cloud-to-cloud motions, coherent streaming, line-of-sight blending, and unresolved velocity gradients. The cloud--cloud velocity dispersion is therefore more directly relevant to the large-scale support of the cloud population \citep{Jeffreson2022}.

The high sensitivity of the MWISP survey provides improved access to
faint CO emission and enables a large molecular-cloud census across the
Galactic disk \citep{2021ApJS..256...32S,Yang2026}. Here we use these clouds to measure the scale-height radial profile of the Galactic molecular layer, estimate the cloud--cloud velocity dispersion, and test whether these motions provide sufficient vertical support for the observed thickness.

\begin{figure*}[ht!]
\centering
\includegraphics[width=1.0\textwidth]{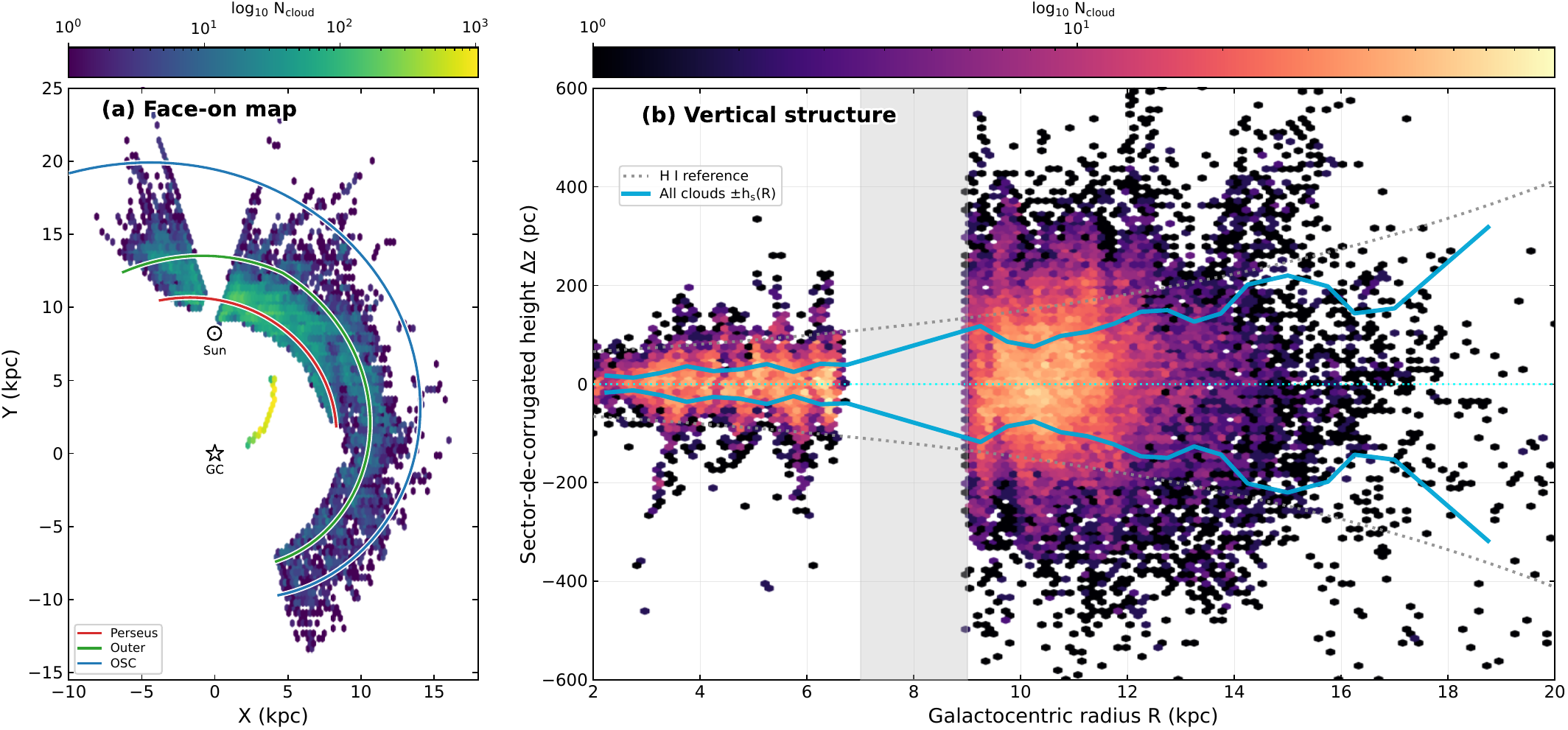}
\caption{Global distribution and vertical flaring structure of the
Galactic molecular disk. (a) Face-on density map of the MWISP molecular-cloud catalog, including clouds outside the radial range adopted for the statistical analysis. The colored curves indicate the CO spiral-arm
fits for the Perseus, Outer, and OSC arms from
\citet{2024ApJ...977L..35S}.
(b) Warp-subtracted and locally recentered cloud heights $\Delta z$ as a
function of Galactocentric radius. The curves show the $\pm h_s(R)$
scale-height envelope measured in this work and the H~{\sc i} reference
profile from \citet{Kalberla2007}, converted to an equivalent
second-moment dispersion. The gray shaded region marks the excluded
interval $7<R<9$~kpc, where kinematic distances are poorly constrained.}
\label{fig:distribution}
\end{figure*}
\section{Data and Measurements}\label{sec:method}
\subsection{MWISP Cloud Sample}\label{sec:sample}
We use a combined MWISP \co\ cloud catalog containing 43,202 molecular structures over $15^\circ<l<230^\circ$ and $|b|<5\fdg25$. This catalog combines 32,069 outer-Galaxy DBSCAN structures \citep{Sun_2024_ApJS_275_35,2024ApJ...977L..35S,Sun2026} with 11,133 tangent-direction clouds identified using GDCluster \citep{liuxin2025}\footnote{The tangent-direction cloud catalog, including cloud positions, LSR velocities, tangent-point distances, effective radii, and masses, has been deposited on ScienceDB and will be publicly available at \url{https://doi.org/10.57760/sciencedb.019bt}.}. The latter constitute the final tangent-point sample over $16^\circ<l<52^\circ$, selected by requiring
$v_{\rm LSR}-v_{\rm tan}(l)\geq-5~{\rm km\,s^{-1}}$, where
$v_{\rm tan}(l)$ is the terminal-velocity curve of \citet{Su2021}. The two algorithms are used in the regimes
where they are most reliable: DBSCAN is adequate in the outer Galaxy, where velocity blending is weaker, whereas GDCluster is needed for the crowded inner-Galaxy spectra. GDCluster decomposes CO spectra into Gaussian components before grouping spatially and kinematically coherent components.

The outer-Galaxy clouds are assigned to the Perseus, Outer, and
Outer Scutum--Centaurus (OSC) arm segments following \citet{2024ApJ...977L..35S}. Their Figures~1a and 3a illustrate the arm associations in longitude--velocity space and the Galactic plane, respectively. We adopt their kinematic distances and Galactocentric coordinates $(R,\phi,z)$ from \citet{Sun2026}, derived using the A5 rotation model of \citet{Reid2019}, with $R_\odot=8.15$~kpc and a circular rotation speed of $\Theta_0=236$~km\,s$^{-1}$.
For the tangent-point sample, we instead adopt the tangent-point
geometry, with $R=R_0\sin l$ and the corresponding geometric
distance used to derive $z$. We focus the statistical analysis on $R\simeq2$--20~kpc, thereby avoiding the Galactic center, the bar-dominated innermost region, and the significantly incomplete outermost edge of the molecular disk.  To reduce the impact of kinematic-distance uncertainties and the limited physical height sampled by the fixed latitude coverage, we exclude the Solar-circle region ($7<R<9$~kpc), where the kinematic-distance determination becomes poorly constrained.

\subsection{Vertical Scale Height}\label{sec:scale_height}

For the vertical analysis, we subtract an adopted large-scale CO warp model from the observed cloud height, $z_{{\rm w},i}=z_{{\rm obs},i}-z_{\rm warp}(R_i,\phi_i)$. The fiducial warp prescription is an $m=1$ model; an alternative $m=1,2$ model is used as a structural systematic test. These warp models are derived from the same outer-Galaxy molecular-cloud sample used here \citep{Sun2026}.

The global warp correction removes the large-scale bending mode but does not fully remove smaller-scale vertical corrugations. We therefore divide the sampled azimuthal range into 15 sectors and recentre the warp-subtracted heights within each radial--azimuthal cell. For clouds in the $k$th radial bin and $s$th azimuthal sector, we define $\Delta z_i = z_{{\rm w},i}-\bar z_{{\rm w},k,s}$, where $\bar z_{{\rm w},k,s}$ is the mass-weighted mean warp-subtracted height in that cell. This local recentering reduces broadening caused by coherent vertical offsets that are not captured by the global warp model. For the cloud-size comparison, we define small and large clouds by
$R_{\rm cloud}<5$~pc and $R_{\rm cloud}\geq5$~pc, respectively, and reference both populations to the same all-cloud radial--azimuthal midplane.

The fiducial molecular scale height in each radial bin is the mass-weighted RMS cloud-center height,
\begin{equation}
 h_s(R_k)=
 \left[
 \frac{\sum_{i\in R_k} M_i\Delta z_i^2}
      {\sum_{i\in R_k} M_i}
 \right]^{1/2}.
 \label{eq:hs}
\end{equation}
This quantity describes the vertical distribution of cloud centers. For comparison, we also compute an annulus-recentered reference profile, in which the warp-corrected heights are centered only by the mass-weighted mean of each radial bin, without the additional azimuthal-sector correction. This reference profile retains azimuthal corrugations within each annulus and therefore gives a larger apparent thickness when such corrugations are present. We use 0.5-kpc radial bins over $2<R<7$ kpc. Beyond $R=9$ kpc, adjacent 0.5-kpc intervals are merged adaptively until they contain at least 500 clouds for $R<15$ kpc and at least 100 clouds at larger radii, resulting in final radial-bin widths of 0.5--2.0~kpc.

\subsection{Cloud--Cloud Velocity Dispersion}
\label{sec:sigma_cc}
We define $\sigma_{\rm cc}$ as the line-of-sight dispersion of
cloud-center systemic velocities about a local kinematic reference, rather than the internal linewidths of individual clouds. For the tangent-point sample defined in Section~\ref{sec:sample}, we use $x=v_{\rm LSR}-v_{\rm tan}(l)$. Because the selection $x\geq-5~{\rm km~s^{-1}}$ truncates the low-velocity side of the distribution, we divide the sample into $1^\circ$ longitude cells and fit a Gaussian distribution to $x$ using a likelihood normalized over the observed range. The fitted width $\sigma_k$ is taken as the line-of-sight cloud--cloud velocity dispersion of cell $k$. The cell variances are then pooled within each radial bin.

For the outer-Galaxy Perseus, Outer, and OSC samples, we analyze the three spiral arms separately because they occupy distinct loci in longitude--velocity space and may exhibit different systematic velocity trends. Combining clouds from different arms could therefore introduce additional velocity scatter unrelated to random cloud-to-cloud motions. We divide each arm into $5^\circ$ longitude cells. This approach allows us to characterize the local velocity field without directly binning clouds by their kinematic Galactocentric radii, which are themselves derived from the observed line-of-sight velocities. In each cell we fit the local longitude--velocity trend, $v_{\rm base}(l)=a_k+b_k(l-l_{0,k})$, using all clouds in that cell, and define $\delta v_i=v_{{\rm LSR},i}-v_{\rm base}(l_i)$. The Gaussian width of the $\delta v_i$ distribution defines the cell-level $\sigma_{{\rm cc},k}$, representing the residual cloud--cloud velocity dispersion after subtracting the local longitude--velocity trend. This local-baseline approach is similar to that adopted by \citet{Zhou2025}. The sensitivity to longitude-cell width and the uncertainties associated with variable radial coverage are discussed in Appendix~\ref{app:velocity_diagnostics}.

When measurements from longitude cells within the same
radial bin or arm segment are combined, we pool their
within-cell variances rather than the individual velocity residuals:
\[
\sigma_{\rm cc} =
\left[
\frac{\sum_k (N_k-1)\sigma_k^2}
     {\sum_k (N_k-1)}
\right]^{1/2},
\]
where $N_k$ is the number of clouds in cell $k$. For the tangent
sample, this gives the $1$-kpc radial measurements. 
Figure~\ref{fig:velocity_structure}. 
For the outer-disk reference
measurements, the $5^\circ$ cells without split or streaming signatures over $195^\circ\leq l\leq230^\circ$ are pooled separately for the Perseus, Outer, and OSC samples. Uncertainties on the pooled measurements are estimated by bootstrap resampling of the contributing longitude cells.

Equal-cloud weighting is adopted for the fiducial measurements, with $\sqrt{M}$-, $\log M$-, and mass-weighted estimates used as sensitivity tests. Residual streaming and other coherent non-circular motions may broaden the measured line-of-sight distributions and therefore bias the inferred random-motion dispersion high. For the cloud-size comparison, the small and large populations defined in \S~\ref{sec:scale_height} are compared within the same longitude cells using the same all-cloud kinematic baseline.

\subsection{Effective Vertical Restoring Density}
\label{sec:rho_dyn}

Under the assumption of velocity isotropy, we use the measured line-of-sight cloud--cloud velocity dispersion as a proxy for $\sigma_z$. We combine the observed scale height with an adopted vertical-support amplitude to define a support-equivalent vertical
restoring density. Under the local harmonic approximation, and neglecting the radial term in the axisymmetric Poisson equation, a tracer population with a vertically constant velocity dispersion satisfies
$h_s\simeq\sigma_z/\nu$ and $\nu^2\simeq4\pi G\rho_{\rm eff}$. We therefore
estimate
\begin{equation}
 \rho_{\rm eff}(R)=\frac{\sigma_z^2}{4\pi G h_s^2(R)}.
 \label{eq:rho_eff}
\end{equation}
The resulting $\rho_{\rm eff}$ is a conditional support-equivalent density, rather than a direct measurement of the Galactic mass density.

\section{Results}\label{sec:results}
\subsection{The Molecular-Cloud Layer Flares}
\label{sec:flaring}
\begin{figure*}[t]
\centering
\includegraphics[width=0.8\textwidth]{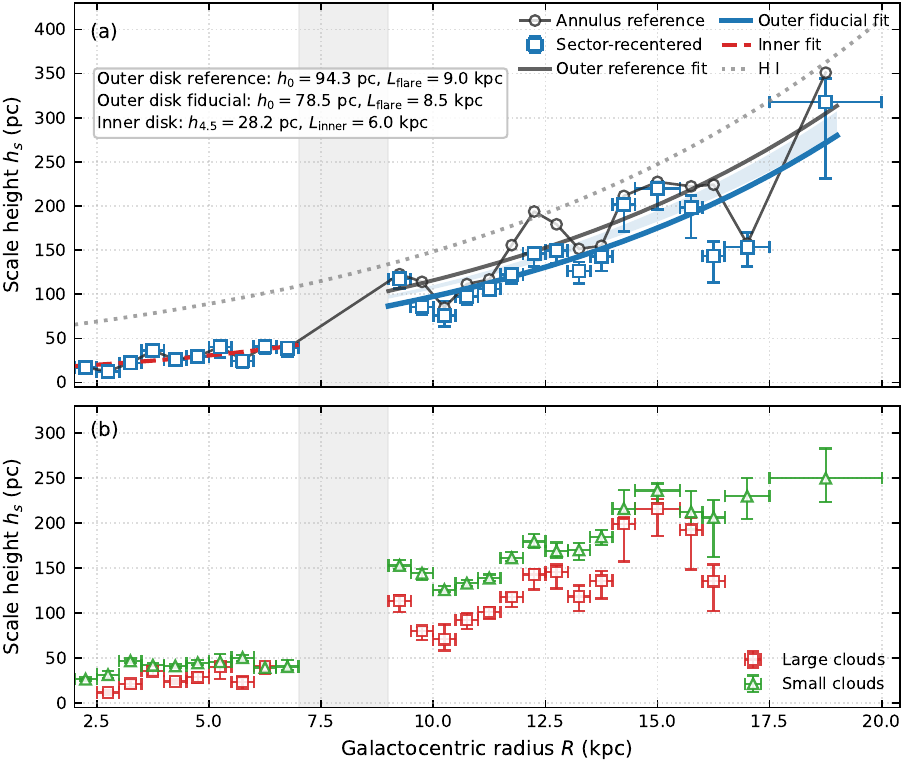}
\caption{
Radial structure of the molecular-cloud layer.
(a) Mass-weighted scale height as a function of Galactocentric radius. Blue squares show the fiducial sector-recentered profile, while gray circles show the annulus-recentered reference profile. Solid curves show the corresponding outer-disk exponential fits; the red dashed curve is the inner-disk fit, and the dotted curve shows an H\,{\sc i} reference profile. The shaded region marks the excluded interval $7<R<9$~kpc.
(b) Sector-recentered scale heights of large ($R_{\rm cloud}\geq5$~pc) and small ($R_{\rm cloud}<5$~pc) molecular clouds. Vertical error bars show the bootstrap intervals, and horizontal bars indicate the radial-bin widths.
}
\label{fig:radial_structure}
\end{figure*}

\begin{figure}
\centering
\includegraphics[width=0.48\textwidth]{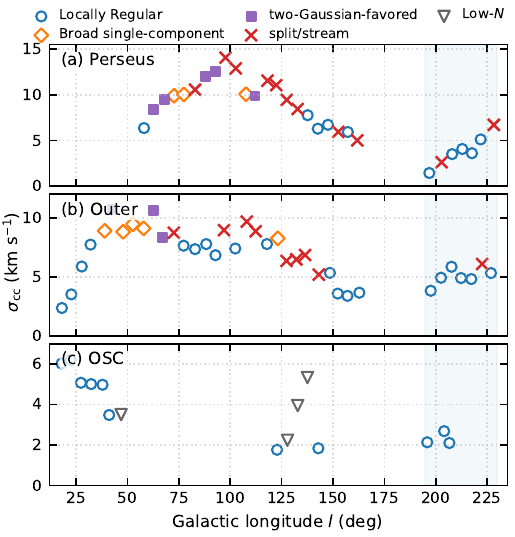}
\caption{
Longitude dependence of the residual line-of-sight cloud--cloud velocity dispersion for the Perseus, Outer, and OSC samples. Symbols indicate the velocity-structure classifications defined in Appendix~\ref{app:velocity_diagnostics}.
}
\label{fig:armlongitude}
\end{figure}

\begin{figure}[!t]
\centering
\includegraphics[width=0.5\textwidth]{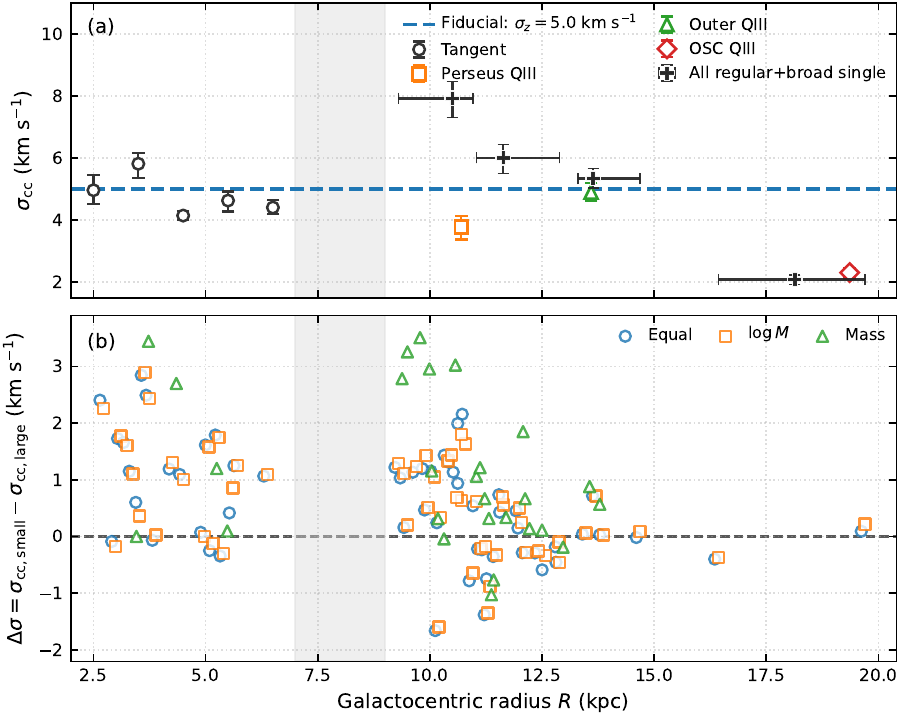}
\caption{
Cloud--cloud velocity dispersion and its dependence on cloud size.
(a) Black circles show the truncation-corrected tangent sample, and colored symbols show the Perseus, Outer, and OSC measurements in the third Galactic quadrant. Additional black symbols show the dispersions pooled in Galactocentric-radius bins across the observed quadrants, excluding low-$N$, split/stream, and two-Gaussian-favored cells. The dashed line marks the adopted fiducial reference $\sigma_{\rm z}=5.0$~km\,s$^{-1}$. (b) Same-cell difference $\Delta\sigma=\sigma_{\rm cc,small}-\sigma_{\rm cc,large}$ for equal-cloud, $\log M$-weighted, and mass-weighted estimates. 
}
\label{fig:velocity_structure}
\end{figure}

Figure~\ref{fig:distribution} shows the spatial distribution of the MWISP cloud sample and the warp-subtracted, sector-recentered cloud heights, while Figure~\ref{fig:radial_structure}a presents the scale-height radial profile. Both the fiducial sector-recentered profile and the radial-only recentered reference profile increase with Galactocentric radius, showing that the molecular-cloud layer is not a constant-thickness disk.

The inner-Galaxy sample traces a thin but radially varying
molecular-cloud layer, with scale heights of $\simeq13$--41~pc and a median
of $\simeq28$~pc over $2<R<7$~kpc. Its radial trend is described by
\[
h(R)=h_{4.5}\exp\left(\frac{R-4.5~{\rm kpc}}{L_{\rm inner}}\right),
\]
yielding
$h_{4.5}=28.2^{+0.1}_{-2.7}$~pc and
$L_{\rm inner}=6.0^{+3.1}_{-0.2}$~kpc.
The quoted statistical uncertainties throughout this section are
derived from cloud-level bootstrap refits. Thus, the molecular-cloud layer shows a measurable radial thickening within the Solar circle.

Beyond the Solar circle, the molecular-cloud layer becomes substantially thicker. The fiducial profile has a median scale height of $\simeq143$~pc over $9<R<20$~kpc and reaches $\simeq318$~pc in the outermost radial bin. The radial-only recentered reference profile is systematically thicker, with an outer-disk median of $\simeq154$~pc, because coherent azimuthal corrugations remain within each annulus.

We fit the outer-disk profile over $9<R<20$~kpc using
\[
 h(R)=h_0\exp\left(\frac{R-R_0}{L_{\rm flare}}\right),
\]
where $h_0$ is the scale height at $R_0=8.15$~kpc. 
The fiducial mass-weighted, sector-recentered profile gives
$h_0=78.5^{+9.4}_{-8.1}$~pc and
$L_{\rm flare}=8.5^{+2.8}_{-1.0}$~kpc. The radial-only recentered profile gives $h_0\simeq94.3$~pc and $L_{\rm flare}\simeq9.0$~kpc. Thus, residual corrugations broaden annulus-averaged thickness measurements but do not account for the observed outer-disk flaring.

Because $7<R<9$~kpc is excluded, we characterize the inner and outer regimes separately rather than impose a single continuous profile. Both large- and small-cloud subsamples show an outward increase in scale
height, with small clouds generally tracing a thicker layer
(Figure~\ref{fig:radial_structure}b). The outward flaring persists under alternative weighting and warp prescriptions and kinematic-distance perturbations
(Appendices~\ref{app:other_checks} and \ref{app:kd_sensitivity}). The latitude-coverage diagnostic further
indicates that the finite survey coverage cannot account for
the observed radial thickening (Appendix~\ref{app:latitude_coverage}).

\begin{figure*}[t]
\centering
\includegraphics[width=0.85\textwidth]{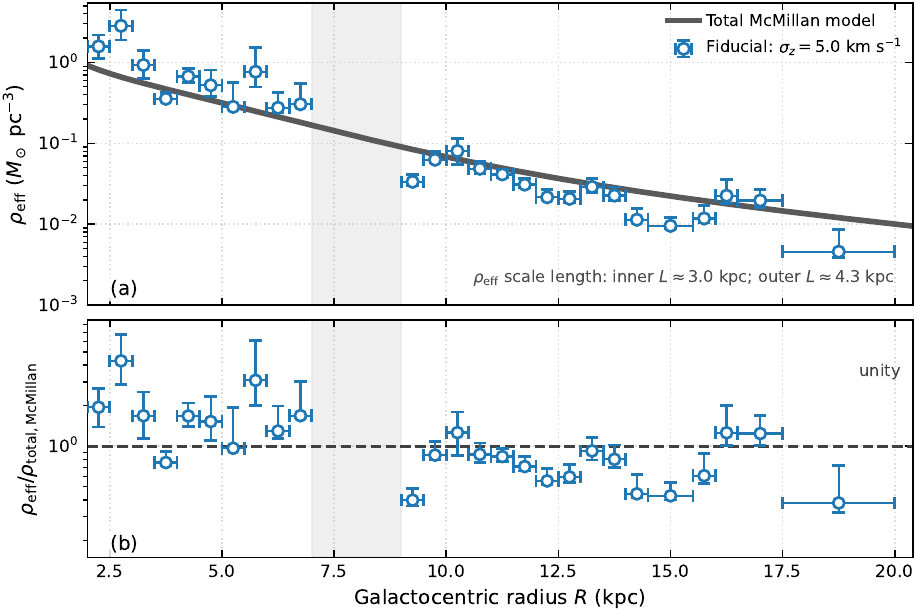}
\caption{
Vertical-support diagnostic inferred from the observed molecular-cloud
scale heights, adopting a constant fiducial
$\sigma_z=5.0$~\kms.
(a) Support-equivalent midplane density $\rho_{\rm eff}$
compared with the total midplane density of the
\citet{McMillan2017} Galactic mass model.
Error bars propagate the scale-height uncertainties.
(b) Ratio of $\rho_{\rm eff}$ to the total McMillan midplane
density. The dashed line marks unity.
}
\label{fig:density_profile}
\end{figure*}

\subsection{Cloud--Cloud Motions}
\label{sec:sigma_results}

The residual velocity distributions vary substantially among the outer-Galaxy arm segments. Several first- and second-quadrant segments exhibit broad, two-Gaussian-favored, or split velocity distributions, whereas the third-quadrant (QIII) portions of the Perseus, Outer, and OSC arms are comparatively regular (see Appendix~\ref{app:velocity_diagnostics} for the classification criteria in Fig.~\ref{fig:armlongitude}). Such regional differences are consistent with previous observations of substantial non-circular motions in parts of the Perseus arm \citep[e.g.,][]{Brand1993,Sakai2019,Reid2019,Peek2022} and broad or split cloud velocity distributions near $l\sim120^\circ$ \citep[e.g.,][]{Zhou2025}. In contrast, much of our QIII sample probes larger Galactocentric radii, where high-mass star formation activity generally declines \citep[e.g.,][]{Urquhart2025}. These differences suggest that the QIII residual dispersions may be less affected by coherent streaming and other localized kinematic disturbances. We therefore adopt the comparatively regular QIII measurements as a reference for the random cloud-to-cloud velocity dispersion in the vertical-support analysis (\S~\ref{sec:support_discussion}), while recognizing that residual coherent motions cannot be entirely excluded. The higher dispersions observed elsewhere may reflect coherent motions, genuinely enhanced random motions, or both; their relative contributions cannot be uniquely determined from the available line-of-sight velocities alone.

Figure~\ref{fig:velocity_structure}a shows these outer-disk measurements together with the truncation-corrected tangent-direction dispersions. The tangent-direction measurements are typically $\simeq4$--6~\kms\ after correcting for the velocity-selection truncation. Tests with tangent-point velocity cuts of $-3$, $-5$, and $-7$~\kms\ yield broadly comparable $\sigma_{\rm cc}$ and preserve the overall inner-disk flaring trend.

In the outer disk, the third-quadrant Perseus, Outer, and OSC measurements are approximately 3.8, 4.9, and 2.3~\kms, respectively. The measurements show no systematic increase in cloud--cloud velocity dispersion toward larger Galactocentric radii, even as the molecular layer flares outward. For comparison, Figure~\ref{fig:velocity_structure}a also shows the residual dispersions pooled in Galactocentric-radius bins across the observed quadrants, using the representative radius of each longitude cell and excluding cells flagged as low-$N$, split/stream, or two-Gaussian-favored. The resulting dispersions are
approximately 7.9, 6.0, and 5.3~\kms\ for
$9\leq R<11$, $11\leq R<13$, and $13\leq R<15$~kpc,
respectively. The outermost bin, $15\leq R<21$~kpc,
yields approximately 2.1~\kms. These broader-sample
measurements show a decreasing trend with radius,
consistent with the absence of a systematic outward
increase in the QIII measurements.

Figure~\ref{fig:velocity_structure}b shows the matched small--large cloud comparison. Small clouds generally have larger $\sigma_{\rm cc}$ than large clouds, with the difference most apparent in the tangent-point sample and weaker and more scattered in the outer disk. The same qualitative tendency is recovered with equal-cloud, $\log M$-, and mass-weighted estimates.

\subsection{Density Implied by the Observed Thickness}
\label{sec:rho_results}
Using Equation~\ref{eq:rho_eff}, we convert the observed scale-height profile into a support-equivalent vertical restoring density. For the pooled QIII sample, the all-cloud dispersion spans $\simeq3.8$--4.9~\kms\ across the tested weighting schemes (Appendix~\ref{app:velocity_diagnostics}). Motivated by these measurements, we adopt a radially constant $\sigma_z=5.0$~\kms\ as the fiducial value for the vertical-support calculation, assuming isotropy. This value is lower than the constant effective H$\,${\sc i} velocity dispersion of $8.3$~\kms\ adopted by \citet{Kalberla2007}, broadly consistent with the dynamically colder molecular component.

For a radially constant support amplitude,
$\rho_{\rm eff}\propto h_s^{-2}$, implying
$L_{\rho,\rm inner}\simeq3.0$~kpc and
$L_{\rho,\rm outer}\simeq4.3$~kpc from the measured scale-height
exponential scale lengths. These values are derived directly from the scale-height fits rather than from independent fits to
$\rho_{\rm eff}$.

Figure~\ref{fig:density_profile} compares the inferred
$\rho_{\rm eff}$ with the total midplane density of the
\citet{McMillan2017} Galactic mass model. For the adopted fiducial $\sigma_z=5.0$~\kms, the support-equivalent density lies below the model total density over much of the outer disk.

\section{Discussion}\label{sec:discussion}
\subsection{Radial Structure in Galactic and Extragalactic Context}
\label{sec:radial_discussion}

Previous CO studies have found that the Galactic molecular layer
generally broadens toward larger Galactocentric radii, although the magnitude and radial extent of this trend depend on the sample and methodology \citep[e.g.,][]{Malhotra1994,nakanishi2006,Marasco2017}. Our cloud-catalog analysis resolves an outward increase in scale height in both the inner and outer radial regimes, showing that the radial variation is not confined to the classical outer-disk flare. The inner-disk thickness is also broadly consistent with the thin molecular layer reported by \citet{Su2021}, extending that work by quantifying its radial dependence.

The molecular-cloud layer remains systematically thinner than the
H$\,${\sc i} reference profile, but both layers flare outward
\citep{Kalberla2007}. The compilation by \citet{Bacchini2019} (their Figure~B.1) also shows outward thickening in classical Cepheids, OB stars, and H$\,${\sc ii} regions, although their scale-height definitions differ from the cloud-center RMS adopted here. Stellar-disk flaring is also population dependent\citep[e.g.,][]{Lian2022,Khanna2025}, with recent measurements of young giants showing a pronounced flare after accounting for the Galactic warp and corrugations \citep{Poggio2026}. The recent two-component dust-disk analysis of \citet{Zhang2026} likewise finds that the thin dust layer thickens with Galactocentric radius over $5<R<14$~kpc.

Observational estimates of molecular-disk thickness in nearby highly inclined galaxies show a range of radial behaviors. CO thickness increases with radius in some systems studied by \citet{Yim2011,Yim2014,Yim2020}, whereas NGC~4565 shows little evidence for a significant radial increase, consistent with recent
higher-resolution ALMA observations \citep{Krahm2026}. Hydrostatic
models likewise often predict outwardly increasing molecular scale
heights \citep[e.g.,][]{Bacchini2019,Patra2019}, although these
estimates are model dependent. Because these studies do not all adopt the same measure of vertical thickness as the cloud-center second moment used here, the comparison is necessarily qualitative. Current observations therefore do not establish a universal molecular-disk flaring behavior among spiral galaxies.

\subsection{Cloud-Motion Support and Effective Density}
\label{sec:support_discussion}
The cloud--cloud velocity dispersion, rather than internal cloud motions, is the relevant kinematic quantity for our support diagnostic, as also indicated by the Milky-Way-like simulations of \citet{Jeffreson2022}. Under the approximate relation
$h_s\simeq\sigma_z/\nu$, the strong radial increase in $h_s$ without a corresponding increase in $\sigma_{\rm cc}$ is more naturally associated with a declining vertical restoring force than with increasing random cloud motions. The absence of an outward increase in $\sigma_{\rm cc}$ is also broadly consistent with the declining cloud--cloud velocity dispersion reported by \citet{Zhou2025}.

Small clouds generally trace a thicker molecular layer
(Figure~\ref{fig:radial_structure}b) and also tend to show larger
cloud--cloud velocity dispersions than large clouds when compared
within the same kinematic environment (Figure~\ref{fig:velocity_structure}b). This correspondence suggests that population-dependent motions may
contribute to the thickness difference. 
A similar size dependence of cloud--cloud velocity dispersion was
reported by \citet{Yuan2025} for molecular clouds in the Local arm. This does not imply that the radial flaring itself is driven by increasing cloud motions, for which no corresponding radial increase is observed.

Assuming isotropy and local equilibrium, Figure~\ref{fig:density_profile} indicates that random cloud--cloud motions with the adopted fiducial $\sigma_z=5.0$~\kms\ provide insufficient vertical support for the observed molecular layer over much of the outer disk. If the higher dispersions observed at $R\simeq9$--13~kpc partly reflect stronger random vertical motions, the inferred support-equivalent density at these radii would increase. Possible explanations for the remaining discrepancy include additional effective support, velocity anisotropy, or departures from vertical equilibrium.

\section{Summary}\label{sec:summary}

Using a large MWISP molecular-cloud catalog, we have characterized the vertical structure and cloud--cloud kinematics of the Galactic molecular disk over a broad radial range. The molecular-cloud layer thickens outward in both the inner and outer Galaxy, and the trend is robust to the main analysis choices and observational tests. Small clouds generally trace a thicker layer and tend to show larger cloud--cloud velocity dispersions than large clouds.

The observed cloud--cloud velocity dispersions show no systematic increase with Galactocentric radius, despite the strong outward flaring. Adopting a fiducial $\sigma_z=5.0$~\kms, the observed scale heights imply a support-equivalent midplane density below the total density of the \citet{McMillan2017} Galactic mass model over much of the outer disk. Under the adopted isotropy and local-equilibrium assumptions, random cloud--cloud motions at this fiducial dispersion alone therefore appear insufficient to support the observed outer molecular layer.

\section*{Acknowledgements}
This research made use of the data from the Milky Way Imaging Scroll Painting (MWISP) project, which is a multiline survey in $^{12}$CO/$^{13}$CO/C$^{18}$O along the northern galactic plane with PMO-13.7m telescope. We are grateful to all the members of the MWISP working group, particularly the staff members at PMO-13.7m telescope, for their long-term support. MWISP was sponsored by National Key R\&D Program of China with grants 2023YFA1608000 \& 2017YFA0402701 and by CAS Key Research Program of Frontier Sciences with grant QYZDJ-SSW-SLH047. Yan S. acknowledges support from the National Natural Science Foundation of China (12573029), the CAS Youth Innovation Promotion Association (Y2022085), and the Light of West China Program (xbzg-zdsys-202212).

\appendix


\section{SCALE-HEIGHT ROBUSTNESS}
\label{app:other_checks}
The outward increase in $h_s(R)$ is recovered with equal,
$\sqrt{M}$, and mass weighting. Differences among the weighting schemes are largest in some sparsely populated bins but do not alter the overall radial trend. Replacing the fiducial $m=1$ warp correction with an $m=1,2$ prescription likewise shifts individual bins without removing the outer-disk flaring. 

\section{Latitude-coverage diagnostic} \label{app:latitude_coverage}
We compared the physical latitude half-height
$z_{\rm lat}=d\sin5.25^\circ$ with the measured $h_s$. In the inner sample, even the minimum $z_{\rm lat}$ exceeds the largest measured $h_s$ by more than a factor of ten. In the outer disk, the median coverage is $\simeq3.1$--$5.9\,h_s$, with $\gtrsim81\%$ of clouds in each radial bin satisfying $z_{\rm lat}>2.5\,h_s$. The finite latitude coverage therefore cannot account for the observed radial thickening.

\section{Kinematic-distance perturbation tests} \label{app:kd_sensitivity}
To assess the effect of kinematic-distance uncertainties, we perturb the cloud distances using uncertainty scalings corresponding to assumed non-circular-motion amplitudes of 3, 5, and 7~\kms, repeat the scale-height measurement, and refit the outer-disk profile. The recovered values span $h_0\simeq86.7$--90.3~pc and $L_{\rm flare}\simeq8.8$--9.3~kpc. These tests are used as robustness checks rather than formal statistical uncertainties, and all three retain the same qualitative exponential flaring signature.

\section{Outer-Galaxy Kinematic Diagnostics}
\label{app:velocity_diagnostics}

The categories in Figure~\ref{fig:armlongitude} are defined from the residual-velocity distributions of individual longitude cells. We flag a cell as strongly split when a two-component Gaussian mixture is favored over a single Gaussian by $\Delta{\rm BIC}>20$, both components have weights $>0.15$, and their separation exceeds three times their pooled component width. Cells with fewer than 30 clouds are marked as low-$N$. Among the remaining cells with $\sigma_{\rm cc}>8~{\rm km\,s^{-1}}$, those with $\Delta{\rm BIC}>10$ are classified as ``two-Gaussian-favored'', while those with $\Delta{\rm BIC}\leq10$ are classified as ``broad single-component''. The other retained cells are classified as ``locally regular''. 

The fixed-longitude cells span different ranges of Galactocentric radius, with typical central-80\% kinematic radial spans ($R_{90}-R_{10}$) of approximately 1.5--2.5 kpc, although some cells span larger ranges. Such variations may introduce additional residual scatter if the local linear fits do not fully capture the underlying systematic velocity gradients. However, because the cloud distances are kinematically derived from the observed line-of-sight velocities, the contribution of this effect to $\sigma_{\rm cc}$ cannot be reliably quantified without independent distance constraints. As a sensitivity test, we repeated the analysis using longitude-cell widths of $2^\circ$, $3^\circ$, $5^\circ$, and $8^\circ$, refitting the local velocity trends in each case. The pooled residual dispersions across all fitted cells vary by less than $0.5~{\rm km\,s^{-1}}$ for each of the three arms. The equal-cloud, $\sqrt{M}$-, and $\log M$-weighted estimates agree closely, while the mass-weighted dispersion is lower.
 
\bibliography{main}
\end{document}